# Curvature-Corrected Liquid-Drop Description of Size-Dependent Thermal Stability in Nanoparticles

**Akankshya Nayak[a], Soumya Ranjan Sahoo[b], Pradip Kumar Sahu[c,*], Bhavya Bhushan[a]**

[a] Department of Physics, School of Applied Sciences, KIIT Deemed to be University, Bhubaneswar 751024, India
[b] UM-DAE Centre for Excellence in Basic Sciences, Mumbai 400098, India
[c] Department of Physics, Siksha 'O' Anusandhan Deemed to be University, Bhubaneswar 751030, India

[*] Corresponding author. E-mail addresses: akankshyanayak26@gmail.com (A. Nayak), soumya.sahoo@cbs.ac.in (S. R. Sahoo), pradip@iopb.res.in (P. K. Sahu), bbhusanfpy@kiit.ac.in (B. Bhushan).

**ABSTRACT**

The melting behavior of materials at the nanoscale can differ from that of their bulk counterparts because surface and curvature contributions become increasingly important as the system size decreases. Within the liquid-drop model (LDM), the cohesive energy of a system is expressed in terms of volume, surface, and curvature contributions, leading to a size-dependent melting relation containing both $1/d$ and $1/d^2$ terms, where $d$ is the nanoparticle diameter. The $1/d^2$ curvature term provides a higher-order correction to the surface contribution and becomes increasingly important at small dimensions. By incorporating curvature effects, the present formulation provides a continuum framework for describing size-dependent thermal stability, including melting-point depression and superheating in nanoparticles, nanowires, and thin films. Comparisons with experimental data show that the curvature-corrected formulation improves the description of size-dependent melting behavior.

## 1. Introduction

The dependence of the melting temperature of nanoparticles on their size has been extensively documented through both experimental observations and theoretical models over the past several decades [1]–[5]. For substrate-supported nanoparticles with relatively free surfaces, it is well established that the melting temperature decreases monotonically as the particle size (1–12 nm) decreases [6]. This reduction is attributed to the increasing dominance of surface atoms, whose reduced coordination leads to weakened cohesive energy and lower thermal stability.

In contrast, embedded nanoparticles exhibit far more complex melting behavior. Numerous studies [7], [8] have shown that depending on the choice of embedding matrix, the melting temperature of nanoparticles can either be depressed below or enhanced above the bulk melting point—a phenomenon commonly identified as superheating when $T_{\mathrm{m}} > T_{\mathrm{mb}}$ [9]. Such contradictory behavior poses fundamental questions regarding the thermodynamic interactions at the nanoparticle–matrix interface. Experimental investigations by Sheng *et al.* [10], [11] demonstrated that the degree of melting-point enhancement or suppression in embedded systems depends sensitively on the extent of epitaxy between the nanoparticle and the surrounding matrix. Strong epitaxial coupling favors superheating, while weak or mismatched interfaces tend to promote melting-point depression [11].

Several theoretical approaches have been proposed to explain the size-dependent melting of free nanoparticles [12]–[18], typically invoking geometric arguments, Lindemann-type vibrational criteria, or surface-energy considerations. Molecular dynamics simulations have also provided significant insight into the melting behavior of finite systems, revealing phenomena such as surface premelting, structural transitions, and size-dependent melting temperatures [19], [20]. However, a complete and unified understanding of both melting-point suppression in free nanoparticles and superheating in embedded nanoparticles has remained difficult. Early attempts by Jiang *et al.* [8], [21], using Lindemann's criterion, suggested that superheating is possible when the diameter of the matrix atoms is smaller than that of the embedded nanoparticles, but this explanation does not fully capture the experimentally observed dependence on surface energetics and interface correlation.

The disregard for curvature effects in previous models [22] is a major drawback. Surface energy is usually treated as the major finite-size correction in classical size-dependent melting models, implicitly assuming a locally planar interface [23]. For relatively big nanoparticles ($R \geq 10$ nm), this approach makes sense; nevertheless, for decreasing sizes, it becomes more erroneous. Specifically, the surface-to-volume ratio rises significantly for particle radii less than a few nanometres, and deviations from planar geometry add extra energetic contributions that surface-only models [24]–[26] fail to account for. Because of this, these models consistently underestimate the total excess energy and can cause substantial differences in the melting temperatures that are anticipated, particularly in the strong size-confinement regime. For instance, the observed nonlinear divergence in melting point depression at tiny scales cannot be reproduced by surface-only models.

Both the existence and curvature of a surface affect local atomic coordination, surface tension, and energy stability in highly curved systems. In nuclear physics, interfacial thermodynamics, and self-bound liquid systems, this extra contribution—known as curvature energy—has been thoroughly investigated. The cohesive energy of finite systems includes a curvature-dependent term proportional to the integral of the mean curvature over the surface, as shown by pioneering work by Myers and Świątecki and later by Rose *et al.* [27], [28]. This contribution provides a subleading but increasingly important correction for small sizes for spherical particles, scaling as $N^{1/3}$ ($\propto R$), where $N$ is the number of atoms. By adding this curvature element, the current model makes up for the energetic contribution that was absent in earlier methods, improving agreement with experimental data and reducing fitting error in a quantifiable way.

The studies [29] on nanoscale droplets, electron–hole liquids, and metallic clusters have confirmed that this energy plays a crucial role in determining the cohesive properties and stability of small systems. Nevertheless, curvature effects have rarely been incorporated into models of size-dependent melting of low-dimensional solids—despite the fact that nanoparticle melting is governed directly by cohesive energy. The need to integrate curvature energy into melting theories becomes even more compelling when considering nanoparticles of non-spherical geometry, such as cylinders (nanowires), thin films, and pancake-shaped clusters, where the mean curvature may vary substantially across the surface.

Recent studies have further demonstrated that the size dependence of nanoparticle melting is influenced not only by the surface-to-volume ratio but also by interfacial structure, surface-energy anisotropy, and the surrounding environment. Wilde reviewed the role of interfaces and matrix confinement in nanoscale structural phase transformations [24]. The influence of surface-energy anisotropy on nanoparticle melting has also been investigated using an asymptotic approach . Models based on bond energy and boundary conditions have extended the description to free-standing and embedded nanoparticles , , while molecular-dynamics simulations continue to provide atomistic estimates of size-dependent melting and crystallization temperatures . More recently, thermodynamic modeling of semiconductor nanocrystals has highlighted the importance of solid–liquid interfacial energy and surface stress . These developments motivate further examination of curvature-dependent contributions to the size-dependent transition temperature.[30][31][25][32][33]

The size dependence of nanoparticle melting has been investigated using surface-energy-based thermodynamic models, curvature-dependent interfacial descriptions, and atomistic simulations. In surface-only liquid-drop formulations, the leading finite-size correction is proportional to the inverse particle diameter. Nanda *et al.* [22] provide a relevant surface-dominated description against which the present calculations are compared. Tolman-type approaches introduce curvature dependence through the radius dependence of the interfacial tension or related interfacial thermodynamic quantities [23], [34]. Such descriptions provide a thermodynamic framework for curved interfaces. The present approach instead introduces an explicit curvature contribution into the finite-system cohesive-energy expansion and examines the resulting inverse-square size correction to the effective transition temperature. The two approaches are conceptually related, and the present formulation should not be interpreted as replacing a general Tolman-type interfacial theory.

The empirical cohesive-energy relations associated with Rose and co-workers [27], [28], [35] provide the motivation for estimating the relative magnitudes of the surface and curvature coefficients. These relations are adopted as phenomenological inputs. The contribution of the present study is therefore the formulation and assessment of a curvature-corrected liquid-drop description, including geometry-dependent expressions and comparisons with available Pb and In nanoparticle data. The novelty lies in this specific formulation and comparative assessment, rather than in the general discovery of curvature effects.

In this work, we establish empirical relations between cohesive energy, surface tension, curvature energy, and melting temperature for a variety of bulk solids and then extend these relations to finite-sized systems based on the liquid-drop model analogy. By incorporating these effects through the general curvature integral

$$E_{\mathrm{c}} = a_{\mathrm{c}} \int H \, \mathrm{d}A, \tag{1}$$

where $H$ (mean curvature) is a fundamental differential geometry quantity which measures a surface's extrinsic curvature at a point and $a_{\mathrm{c}}$ is constant for a given material. Now, we can derive a unified phenomenological expression for the cohesive energy per atom that includes both surface and curvature corrections, enabling a more phenomenological description of nanoscale melting for spherical and cylindrical geometries simultaneously.

The sign of a curvature contribution requires a specified convention for the surface normal, the definition of mean curvature, and the sign of the corresponding material coefficient. In the present free-particle calculations, we adopt a positive effective curvature coefficient and obtain a negative correction to the predicted transition temperature. This choice is appropriate to the phenomenological description used here but should not be interpreted as a universal sign rule for arbitrary interfaces. For embedded particles, concave interfaces, and systems with substantial matrix–particle interactions, the effective curvature contribution must be assessed using the relevant interfacial energetics and geometry.

Using these curvature-corrected cohesive energies, we derive a generalized empirical relation between $T_{\mathrm{m}}$ and $d$,

$$\frac{T_{\mathrm{m}}(d)}{T_{\mathrm{mb}}} = 1 - \frac{\beta}{d} - \frac{\alpha}{d^2}, \tag{2}$$

where $T_{\mathrm{mb}}$ is the melting temperature of the bulk material and the new curvature-dependent term proportional to $d^{-2}$ significantly alters melting behavior at small sizes. This formula is then systematically extended to low-dimensional systems, including spherical nanoparticles, cylindrical nanoparticles (nanowires), pancake-like nanoparticles where the length of nanoparticles $l \ll d$, long thin nanowires ($l \gg d$), thin films with anisotropic curvature, and embedded nanoparticles with epitaxial correlation leading to superheating.

The present model should be distinguished from approaches that account for size dependence exclusively through a leading inverse-size term or through a curvature-dependent interfacial tension. Tolman's theory and subsequent analyses address the dependence of surface tension on interface curvature [26], whereas other models describe size-dependent melting through surface energy, bond energy, or boundary-condition effects [25], [30], [31], [33]. In the present formulation, the additional $1/d^2$ contribution is introduced explicitly into the transition-temperature relation as a higher-order correction to the leading $1/d$ term. Its usefulness must therefore be assessed by examining the physical definition of its coefficient, the consistency of the fitted parameters, and the improvement in agreement with the available data. The second-order term is a feature of the proposed model and should not be interpreted as a universal law for all materials or interface geometries.

We derive explicit relations for the melting temperature in each geometry using their respective surface-to-volume ratios. Furthermore, we demonstrate how curvature effects modify the size-dependent melting behavior for pancake-shaped clusters, thin films, and nanowires—geometries where traditional spherical approximations fail. Finally, we extend the theory to examine the superheating of nanoparticles embedded within matrices of different surface energies. By incorporating curvature effects and interfacial epitaxy, we show that superheating occurs when the effective surface energy of the nanoparticle–matrix interface exceeds that of the nanoparticle itself.

The paper is organized as follows. The formulation of the empirical relation for size-dependent melting is discussed in Sec. 2, such as spherical, cylindrical and general geometries nanoparticles. The cohesive energy and its relationship with the melting temperature are discussed in Secs. 3 and 4 for spherical and cylindrical nanoparticles. The size-dependent melting is discussed for different nanoparticles in Sec. 5. The superheating of nanoparticles with curvature correction are done in Sec. 6. Finally, in Secs. 7 and 8, we present discussions and conclusion, respectively.

## 2. Empirical Relation for Size-Dependent Melting

The melting behavior of nanoparticles is fundamentally governed by the reduction of cohesive energy as particle size decreases. Traditionally, this size dependence has been described using surface-energy arguments alone, where the presence of under-coordinated atoms at the surface lowers the average binding energy. However, at sufficiently small sizes—typically below 10 nm—the geometric curvature of the particle surface becomes an equally important factor in determining its energetic stability [36]. The conventional treatment, which assumes a locally planar surface, fails to capture these curvature-induced effects. To derive an accurate expression for the cohesive energy and melting temperature of nanoparticles, it is therefore necessary to explicitly incorporate curvature energy into the theoretical framework.

Curvature energy arises because, on a curved surface, atoms experience a modified local environment compared to a flat interface. The reduced coordination and altered interatomic distances depend not only on the presence of a boundary but also on its curvature, quantified by the mean curvature

$$H = \frac{1}{2} \left(\frac{1}{R_1} + \frac{1}{R_2}\right), \tag{3}$$

where $R_1$ and $R_2$ are the principal radii of curvature (the maximum and minimum values of the normal curvature of a surface at a specific point). For nanoparticles, this curvature modifies the local binding forces and therefore contributes an additional term to the total cohesive energy. A general energetic correction proportional to the integral of the mean curvature over the particle surface is thus introduced:

$$E_{\mathrm{c}} = a_3 \, N^{1/3} \, B_{\mathrm{k}}, \tag{4}$$

$$\text{where} \quad B_{\mathrm{k}} = \frac{N^{-1/3}}{8\pi r_{\mathrm{a}}} \int_S \left(\frac{1}{R_1} + \frac{1}{R_2}\right) \mathrm{d}S = \frac{N^{-1/3}}{8\pi r_{\mathrm{a}}} \int_S 2H \, \mathrm{d}S,$$

where $a_3$ is the curvature-energy coefficient, dependent on the material's bulk cohesive energy, atomic radius, and surface energetics. This integral formulation is consistent with long-established results in nuclear physics (Myers–Świątecki curvature term) [28], thermodynamics of curved interfaces (Tolman's correction) [34], and cohesive-energy expansions for finite systems (Rose universal equation) [27].

The curvature energy for spherical and cylindrical particles are given in Appendix A and final expressions are given in Table 1.

**Table 1: Curvature contribution for spherical and cylindrical particles.**

| Spherical ($E_{\mathrm{c}}$) | Cylindrical ($E_{\mathrm{c}}$) |
| --- | --- |
| $\frac{a_3 \, N^{1/3}}{r_{\mathrm{a}}}$ | $\frac{a_3 \, N^{1/3}}{2r_{\mathrm{a}}}$ |

### Importance of Curvature for General Nanoparticle Geometries

Nanoparticles are often far from perfectly spherical. Geometries such as pancake-shaped clusters, nanowires, nanorods, thin films, and faceted particles all possess different curvature distributions. The general curvature integral Eq. (4) provides a unified method for systematically incorporating curvature effects in these geometries. Whether the mean curvature is constant (as in spheres), partially constant (nanowires), or varying significantly (pancake-shaped nanoparticles), the curvature energy contributes a geometry-dependent correction to cohesive energy and subsequently to melting temperature.

The dominant physical implication is that curvature modifies the cohesive energy, causing particles with higher curvature (smaller radii, sharper edges, or anisotropic surfaces) to melt at lower temperatures. This curvature dependence becomes essential when extending size-dependent melting theories beyond spherical particles to realistic nanostructures used in experiments and applications.

## 3. Cohesive Energy

One of the central achievements of the classical liquid-drop model is its ability to describe the energetic properties of finite systems using only geometric arguments involving volume and surface contributions. In nuclear physics, this model provides a remarkably intuitive description of nuclear binding and spontaneous fission. A similar framework applies to finite condensed-matter systems such as atomic clusters and nanoparticles, whose properties are dominated not only by bulk atoms but by the large fraction of atoms residing at or near the surface. Because these surface atoms possess reduced coordination, the cohesive energy of a nanoparticle can be effectively represented by a combination of a bulk (volume) term and a finite-size correction arising from its boundary. When applied to nanoscale systems, the liquid-drop model therefore offers a natural description of how the cohesive energy decreases as particle size decreases.

According to the liquid-drop model [28], [37], [38], we can define the total cohesive energy ($E_{\mathrm{b}}$) of a nanoparticle of $N$ atoms equal to the volume energy $a_{\mathrm{v}}N$ minus the surface energy $4\pi r_{\mathrm{a}}^{2}N^{2/3}\gamma$ and curvature energy.

For spherical nanoparticle:

$$E_{\mathrm{b}} = a_{\mathrm{v}}N - 4\pi r_{\mathrm{a}}^{2}\gamma\, N^{2/3} - \frac{a_{3}}{r_{\mathrm{a}}}\, N^{1/3}. \tag{5}$$

For cylindrical nanoparticle:

$$E_{\mathrm{b}} = a_{\mathrm{v}}N' - 4\pi r_{\mathrm{a}}^{2}\gamma\, N'^{2/3} - \frac{a_{3}}{2r_{\mathrm{a}}}\, N'^{1/3}. \tag{6}$$

Here, $N$ and $N'$ are the number of atoms in spherical and cylindrical shape nanoparticle. $N$ and $N'$ will be same if the spherical and cylindrical volume will be equal. Hence, the cohesive energy per atom, i.e., $E_{\mathrm{b}}/N = a_{\mathrm{v,d}}$. The cohesive energy per atom has been derived in Appendix B for spherical and cylindrical nanoparticle as given by

$$a_{v,d} = a_v - \frac{6V_0\gamma}{d} - \frac{4r_a a_3}{d^2}, \tag{7}$$

and

$$a_{v,d} = a_v - \frac{6.6V_0\gamma}{d} - \frac{2.44r_a a_3}{d^2}. \tag{8}$$

Equations (7) and (8) together indicate that the cohesive energy per atom decreases with decreasing particle size. The magnitude of this reduction is governed by material-specific parameters, including the atomic radius $r_a$, deduced from the atomic volume through $V_0 = 4\pi r_a^3/3$, the surface-energy coefficient $\gamma$, and the curvature-energy coefficient $a_3$. This size-dependent reduction in cohesive energy provides a qualitative explanation for the observed dependence of the energy required to extract an atom from a finite cluster, consistent with experimental findings reported in the literature [39].

It should be emphasized that $\gamma$ in the present formulation represents an effective surface-energy parameter within the liquid-drop approximation. In real nanoparticles, the surface free energy may depend on several microscopic factors, including crystallographic orientation, surface termination, surface reconstruction, curvature, strain, chemical environment, and particle size. These effects are not treated explicitly in the present continuum formulation. Accordingly, the model should be regarded as a phenomenological framework in which the leading surface contribution is represented by an effective surface-energy parameter $\gamma$, while the additional curvature contribution accounts for the leading higher-order geometric correction.

## 4. Empirical Relation Between Cohesive Energy and Melting Temperature

Rose *et al.* [27], [35] demonstrated that the surface and curvature contributions to the cohesive energy are not independent but are related to the bulk cohesive energy through nearly universal proportionality constants. Specifically, they obtained the following relations:

$$a_s = 0.82\, a_v \quad \text{and} \quad a_c = 0.7\, a_v,$$

which were subsequently validated experimentally for alkali-metal clusters, including Li, Na, and K [37].

### Determination of the Curvature-Energy Coefficient

The curvature-energy coefficient is determined using a Rose-type scaling relation for finite systems, according to which the curvature contribution is parameterized as

$$E_c \simeq 0.7\, a_v\, N^{1/3}, \tag{9}$$

where $a_v$ is the bulk cohesive energy per atom and $N$ is the number of atoms. For spherical nanoparticles, the curvature-energy expression derived in Appendix A is

$$E_{\mathrm{c}} = \frac{a_3^{(\mathrm{sph})}}{r_{\mathrm{a}}} N^{1/3}, \tag{10}$$

where $a_3^{(\mathrm{sph})}$ is the spherical curvature-energy coefficient and $r_{\mathrm{a}}$ is the atomic radius. Comparing Eqs. (9) and (10) gives $a_3^{(\mathrm{sph})}/r_{\mathrm{a}} = 0.7a_{\mathrm{v}}$. Consequently,

$$a_3^{(\mathrm{sph})} = 0.7\, a_{\mathrm{v}}\, r_{\mathrm{a}}. \tag{11}$$

For cylindrical nanoparticles, the curvature-energy expression obtained from the adopted cylindrical normalization is

$$E_{\mathrm{c}} = \frac{a_3^{(\mathrm{cyl})}}{2r_{\mathrm{a}}} N^{1/3}, \tag{12}$$

where $a_3^{(\mathrm{cyl})}$ denotes the corresponding coefficient. Extending the reference scaling in Eq. (9) to this geometry and comparing the coefficients yields $a_3^{(\mathrm{cyl})}/(2r_{\mathrm{a}}) = 0.7a_{\mathrm{v}}$. Thus, within this phenomenological extension,

$$a_3^{(\mathrm{cyl})} = 1.4\, a_{\mathrm{v}}\, r_{\mathrm{a}}. \tag{13}$$

The spherical and cylindrical coefficients therefore differ by a factor of two under the adopted normalization. This factor follows from the respective curvature-energy expressions and should be interpreted as a geometry-dependent feature of the present parameterization, rather than as a universal result established by the Rose relation alone. The applicability of the same reference scaling to cylindrical particles is an assumption of the present model.

Tateno [40] derived an expression for the bulk melting temperature, $T_{\mathrm{m}}$, in terms of the cohesive energy by invoking Lindemann's criterion of melting. According to this criterion, a crystalline solid loses its structural stability when the mean amplitude of atomic vibrations exceeds a critical fraction of the interatomic spacing. Accordingly, melting is expected to occur when the root-mean-square displacement of the atoms reaches a value comparable to a fixed fraction of the equilibrium interatomic separation.

Within the Lindemann approach, the average atomic displacement associated with thermal lattice vibrations at the melting temperature can be expressed as $f\, r_0$, where $r_0$ denotes the equilibrium interatomic separation and $f$ is a dimensionless parameter characteristic of the material. In nanoparticles, however, the vibrational amplitudes and effective force constants may differ between surface and interior atoms because of their different local coordination environments. Consequently, the effective Lindemann parameter may depend on particle size and coordination. In the present phenomenological treatment, these effects are incorporated through an effective, material-dependent Lindemann parameter without explicitly resolving separate surface and bulk vibrational populations. This approximation becomes increasingly restrictive as the particle size approaches the ultrasmall regime, where surface atoms constitute a substantial fraction of the nanoparticle.

Following this approach, the thermal energy at the melting temperature is written as

$$E_{\mathrm{m}} = k_{\mathrm{B}} T_{\mathrm{m}} = K (f\, r_0)^2, \tag{14}$$

where $K$ is the force constant associated with lattice vibrations. Szigeti [41] established a relationship between the force constant $K$ and the bulk cohesive energy $a_{\mathrm{v}}$, given by

$$K = \frac{n\, a_{\mathrm{v}}}{3 Z\, {r_0}^2}. \tag{15}$$

Combining Eqs. (14) and (15), we obtain

$$T_{\mathrm{m}} = \frac{n\, a_{\mathrm{v}} f^2}{3 Z\, k_{\mathrm{B}}}. \tag{16}$$

Here, $n$ denotes the exponent characterizing the repulsive component of the interatomic interaction potential, $Z$ represents the atomic valency, $f$ is a dimensionless parameter defined as the ratio of the atomic displacement at the melting temperature $T_{\mathrm{m}}$ to the equilibrium interatomic separation, and $k_{\mathrm{B}}$ is the Boltzmann constant. Since Eq. (16) establishes a direct relationship between the bulk cohesive energy and the melting temperature, the size dependence of the melting temperature of nanoparticles can be estimated by replacing the bulk cohesive energy $a_{\mathrm{v}}$ in Eq. (16) with the size-dependent cohesive energy $a_{\mathrm{v,d}}$, obtained from Eqs. (7) and (8) [42].

It should be noted, however, that the cohesive energy obtained within the liquid-drop model describes the energetics of a finite system and does not, by itself, provide a complete description of solid–liquid phase equilibrium. From this perspective, relating the melting or thermal-instability temperature to the cohesive energy normalized by the coordination number provides an empirical approach to describing the size dependence. To establish this relationship, the cohesive energy per coordination number for a range of elemental solids is plotted against the corresponding bulk melting temperatures. The cohesive energies per atom are taken from Refs. [43], [44], while the cohesive energy per coordination number is calculated following the procedure described in Ref. [22].

To distinguish between the different energy quantities, we denote the positive magnitude of the cohesive energy per atom by $E_{\mathrm{coh}}$. The coordination-normalized cohesive energy is defined as ${E_{\mathrm{coh}}}^{(\mathrm{coord})} = E_{\mathrm{coh}} / Z_{\mathrm{coord}}$, where $Z_{\mathrm{coord}}$ is the coordination number used in the empirical normalization. This quantity is distinct from the atomic valency appearing in the force-constant relation.

The approximately linear relationship between the coordination-normalized cohesive energy and the bulk melting temperature is treated as an empirical calibration:

$${E_{\mathrm{coh}}}^{(\mathrm{coord})} = S\, T_{\mathrm{m,b}} + c, \tag{17}$$

where $S$ and $c$ are the fitted slope and intercept, respectively. For diamond-structure materials, including C, Si, Ge, and Sn, the corresponding slope is $S = 5.736 \times 10^{-4}$ eV K$^{-1}$. The fitted slopes for diamond, body-centred cubic (bcc), and face-centred cubic (fcc) structural classes are $5.736 \times 10^{-4}$, $5.919 \times 10^{-4}$, and $5.524 \times 10^{-4}$ eV K$^{-1}$, respectively. These variations indicate that the empirical relationship depends on the crystal structure. Accordingly, the value of $S$, together with the corresponding intercept $c$, is specific to the material set and normalization used in the original calibration and should not be regarded as a universal thermodynamic constant.

The calibration is based on C, Si, Ge, and Sn. Its extension to Pb (fcc crystal structure) and In (tetragonal crystal structure) constitutes an extrapolation whose reliability depends on the similarity of their bonding, crystal structures, cohesive energetics, and thermal transitions to those of the calibration materials. This limitation is explicitly retained in the present phenomenological model.

## 5. Size-Dependent Melting of Nanoparticles

As discussed in Appendix A, the bulk cohesive energy has been reported to be related to the surface and curvature contributions through a nearly universal empirical relationship. In the present analysis, we assume that this relationship remains applicable at the nanoscale. This assumption allows the cohesive energy of a nanoparticle to be related to its melting temperature, $T_{\mathrm{m}}$. The resulting expressions for spherical and cylindrical nanoparticles are derived in detail in Appendix C.

For spherical nanoparticles, this relationship takes the form

$$a_{\mathrm{v,d}} = 0.0005736\, T_{\mathrm{m}} + c, \tag{18}$$

Combining the volume, surface, and curvature contributions then gives

$$\frac{T_{\mathrm{m}}}{T_{\mathrm{mb}}} = 1 - \frac{\beta}{d} - \frac{\alpha}{d^2}. \tag{19}$$

The coefficients $\beta$ and $\alpha$, which quantify the surface and curvature contributions, respectively, are defined as

$$\beta = \frac{6V_0\gamma}{0.0005736\, T_{\mathrm{mb}}}, \qquad \alpha = \frac{4r_{\mathrm{a}}a_3}{0.0005736\, T_{\mathrm{mb}}}, \tag{20}$$

where $T_{\mathrm{mb}}$ is the bulk melting temperature, $V_0$ is the atomic volume, $\gamma$ is the effective surface-energy parameter, $r_{\mathrm{a}}$ is the atomic radius, and $a_3$ is the curvature-energy coefficient. The use of a size-dependent effective temperature is a phenomenological assumption.

The $1/d^2$ term represents the leading curvature correction in the liquid-drop expansion. However, it does not provide a complete description of all nanoscale changes in surface free energy. In real nanoparticles, the surface free energy [24]–[26] may also depend on surface reconstruction, crystallographic faceting, chemical termination, strain, and size-dependent surface chemistry. These microscopic effects are not treated explicitly in the present continuum formulation.

**Table 2: Material parameters [8], [43] used in the present calculations.**

| Material | $T_{mb}$ (K) | $\gamma$ (J/m$^2$) | $a_v$ (eV/atom) | $V_0$ (nm$^3$/atom) | $r_a$ (nm) | $a_3^{(sph)}$ (eV·nm) | $a_3^{(cyl)}$ (eV·nm) |
| --- | --- | --- | --- | --- | --- | --- | --- |
| Pb | 600.6 | 0.544 | 2.03 | 0.03032 | 0.1934 | 0.2748 | 0.5496 |
| In | 429.76 | 0.638 | 2.51 | 0.02617 | 0.1842 | 0.3236 | 0.6473 |

Using the parameters listed in Table 2, Fig. 1 compares the reduced melting temperature, $T_m/T_{mb}$, of Pb and In nanoparticles as a function of inverse diameter, $1/d$. The figure shows predictions from the present curvature-corrected liquid-drop model and the surface-only formulation of Ref. [22], together with the available experimental data.

For both Pb and In nanoparticles, the curvature-corrected model includes the additional $\alpha/d^2$ term, whereas the surface-only formulation includes only the $\beta/d$ term. The relative importance of the curvature contribution increases as the particle diameter decreases, producing a more pronounced nonlinear size dependence in the predicted melting temperature. At sufficiently large diameters, by contrast, the $1/d^2$ term becomes small compared with the surface term. The predictions of the two models therefore converge toward one another and approach the bulk melting temperature.

The experimental data are taken from Refs. [45], [46]. For $d > 10$ nm, the two formulations give relatively similar predictions because the curvature contribution is small. At smaller diameters, the curvature-corrected model deviates more strongly from the surface-only model and describes the experimental size dependence more closely for the datasets considered.

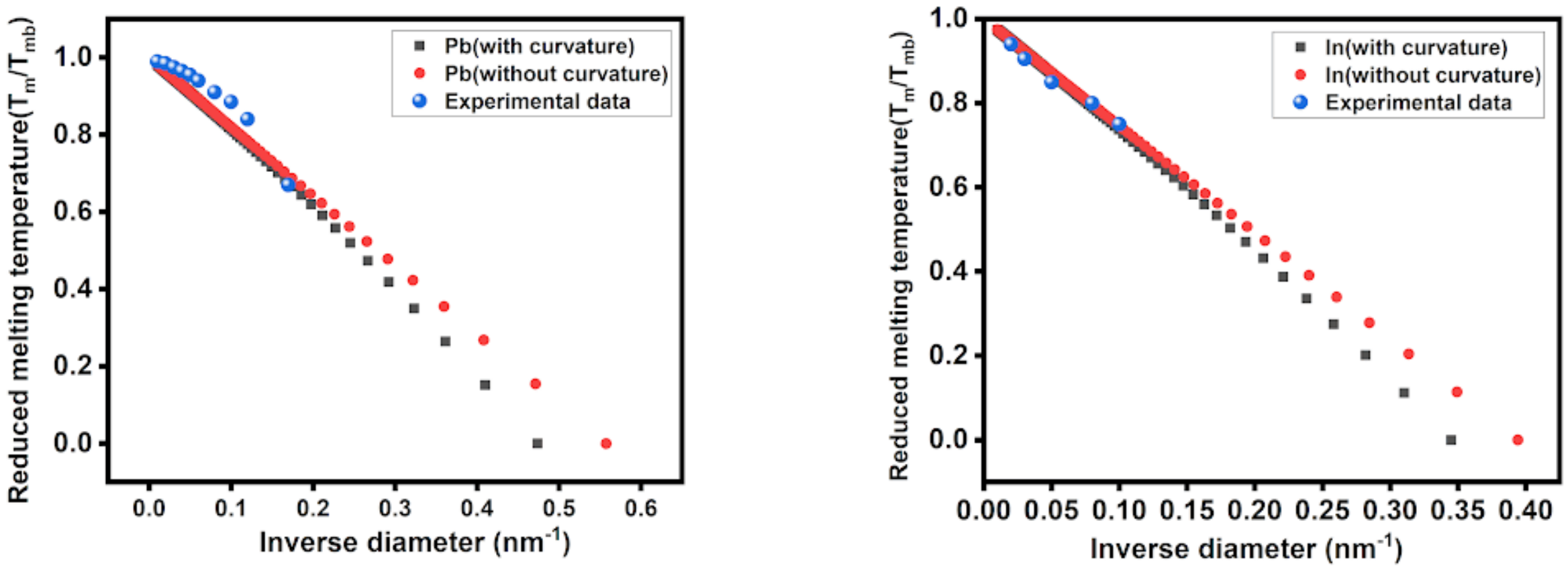

**Figure 1:** The left and right panels show the reduced melting temperature ($T_m/T_{mb}$) of Pb and In nanoparticles, respectively, as a function of inverse diameter ($1/d$). The theoretical predictions with and without the curvature correction are compared with experimental data for spherical nanoparticles [45], [46].

For cylindrical nanoparticles, the corresponding expression is given below; its derivation is presented in Appendix C.

$$\frac{T_{\mathrm{m}}}{T_{\mathrm{mb}}} = 1 - \frac{\beta'}{d} - \frac{\alpha'}{d^2}, \tag{21}$$

where

$$\beta' = \frac{6.6 V_0 \gamma}{0.0005736\ T_{\mathrm{mb}}}, \quad \text{and} \quad \alpha' = \frac{2.44 r_{\mathrm{a}} a_3}{0.0005736\ T_{\mathrm{mb}}}.$$

In Fig. 2, the melting behaviour of cylindrical Pb and In nanoparticles is shown as a function of diameter, $d$. The left panel shows the absolute melting temperature, $T_{\mathrm{m}}$, and the right panel shows the reduced melting temperature, $T_{\mathrm{m}}/T_{\mathrm{mb}}$. In both cases, the solid curves represent the full liquid-drop model, including the curvature correction, $\alpha'/d^2$, whereas the dashed curves represent the surface-only model, which contains only the $\beta'/d$ term. Compared with spherical particles, the cylindrical geometry produces a larger curvature contribution and therefore a stronger suppression of the melting temperature at small diameters. As $d$ increases, the curvature term becomes negligible and both predictions approach the bulk melting temperature, $T_{\mathrm{mb}}$. This comparison illustrates the influence of particle geometry and curvature on nanoscale melting. Experimental data for the reduced melting temperature of cylindrical nanoparticles are not available.

These results suggest that including curvature effects improves agreement with the available experimental observations, particularly at smaller particle sizes, where curvature contributions become more important. Tables 3 and 4 compare the surface contribution, curvature contribution, and melting temperature of spherical and cylindrical Pb and In nanoparticles at different diameters. The curvature contribution becomes particularly significant for diameters below 10 nm.

Size-dependent melting relations for spherical nanoparticles have previously been derived using purely thermodynamic considerations [6], [12] and models based on surface–phonon instability [47]. These approaches do not explicitly include the curvature contribution considered here. The present formulation therefore incorporates an additional curvature term to improve the quantitative description of melting behaviour at small particle sizes.

**Table 3: Comparison of surface, curvature contribution, and melting temperature for spherical and cylindrical Pb nanoparticles at different diameters.**

| $d$ (nm) | Sphere | | | Cylinder | | |
| --- | --- | --- | --- | --- | --- | --- |
| | $\beta/d$ | $\alpha/d^2$ | $T_{\mathrm{m}}$ (K) | $\beta'/d$ | $\alpha'/d^2$ | $T_{\mathrm{m}}$ (K) |
| 5 | 0.05745 | 0.02468 | 551.27 | 0.06320 | 0.03011 | 544.56 |
| 10 | 0.02873 | 0.00617 | 579.64 | 0.03160 | 0.00753 | 577.10 |
| 15 | 0.01915 | 0.00274 | 587.45 | 0.02107 | 0.00335 | 585.94 |
| 20 | 0.01436 | 0.00154 | 591.05 | 0.01580 | 0.00188 | 589.98 |
| 25 | 0.01149 | 0.00099 | 593.11 | 0.01264 | 0.00121 | 592.29 |

| $d$ (nm) | Sphere | | | Cylinder | | |
|---|---|---|---|---|---|---|
| | $\beta/d$ | $\alpha/d^2$ | $T_m$ (K) | $\beta'/d$ | $\alpha'/d^2$ | $T_m$ (K) |
| 30 | 0.00958 | 0.00069 | 594.44 | 0.01053 | 0.00084 | 593.77 |
| 35 | 0.00821 | 0.00050 | 595.37 | 0.00903 | 0.00062 | 594.81 |
| 40 | 0.00718 | 0.00039 | 596.06 | 0.00790 | 0.00047 | 595.57 |
| 45 | 0.00638 | 0.00031 | 596.58 | 0.00702 | 0.00037 | 596.16 |
| 50 | 0.00575 | 0.00025 | 597.00 | 0.00632 | 0.00030 | 596.62 |

**Table 4: Comparison of surface, curvature contribution, and melting temperature for spherical and cylindrical In nanoparticles at different diameters.**

| $d$ (nm) | Sphere | | | Cylinder | | |
|---|---|---|---|---|---|---|
| | $\beta/d$ | $\alpha/d^2$ | $T_m$ (K) | $\beta'/d$ | $\alpha'/d^2$ | $T_m$ (K) |
| 5 | 0.08128 | 0.03869 | 378.20 | 0.08941 | 0.04720 | 371.05 |
| 10 | 0.04064 | 0.00967 | 408.14 | 0.04470 | 0.01180 | 405.48 |
| 15 | 0.02709 | 0.00430 | 416.27 | 0.02980 | 0.00524 | 414.70 |
| 20 | 0.02032 | 0.00242 | 419.99 | 0.02235 | 0.00295 | 418.89 |
| 25 | 0.01626 | 0.00155 | 422.11 | 0.01788 | 0.00189 | 421.26 |
| 30 | 0.01355 | 0.00108 | 423.48 | 0.01490 | 0.00131 | 422.79 |
| 35 | 0.01161 | 0.00079 | 424.43 | 0.01277 | 0.00096 | 423.86 |
| 40 | 0.01016 | 0.00061 | 425.13 | 0.01118 | 0.00074 | 424.64 |
| 45 | 0.00903 | 0.00048 | 425.67 | 0.00993 | 0.00058 | 425.24 |
| 50 | 0.00813 | 0.00039 | 426.10 | 0.00894 | 0.00047 | 425.71 |

Using the experimentally reported atomic volume $V_0$, surface energy $\gamma$, and bulk melting temperature $T_{mb}$, we evaluate the surface coefficient $\beta$ for each element. The curvature coefficient $\alpha$ is estimated in the same way using the reported atomic radius, $r_a$, curvature-energy coefficient, $a_3$, and bulk melting temperature. Notably, the values of $\beta$ obtained from the present empirical relation agree well with those predicted by the surface–phonon instability model [48].

**Table 5: Comparison of the RMSE for the surface-only model of Ref. [22] and the present curvature-corrected model.**

| Material | Ref. [22] | Present Model | Improvement (%) |
|---|---|---|---|
| Pb | 0.1051 | 0.0983 | 6.47 |
| In | 0.1402 | 0.1352 | 3.52 |

To quantify the performance of the curvature-corrected model, we calculate the root-mean-square error (RMSE) between the experimental and theoretical normalized melting temperatures using

$$\text{RMSE} = \sqrt{\left[ (1/N) \sum_{i=1}^{N} \left[ (T_{\text{m}}/T_{\text{mb}})_i^{\text{exp}} - (T_{\text{m}}/T_{\text{mb}})_i^{\text{th}} \right]^2 \right]}. \tag{22}$$

Table 5 summarizes the comparison. For Pb nanoparticles, the RMSE decreases from 0.1051 for the surface-only model of Nanda *et al.* [22] to 0.0983 for the present curvature-corrected model, an improvement of 6.47%. For In nanoparticles, the RMSE decreases from 0.1402 to 0.1352, corresponding to an improvement of 3.52%. The curvature-corrected model yields a lower RMSE than the surface-only model for both the Pb and In datasets considered here. The reductions are approximately 6.47% for Pb and 3.52% for In. These results indicate a modest improvement for the datasets examined, but do not establish that the curvature-corrected model is universally superior to other models of nanoparticle melting.

The coefficients $\alpha$ and $\beta$ are derived from the liquid-drop model parameters and are not independently fitted or optimized against the experimental melting-temperature data. Thus, the curvature-corrected formulation provides a theoretically motivated extension of the surface-only model without introducing an additional freely adjustable parameter in the experimental regression. The statistical evidence for the curvature contribution is therefore assessed separately from its physical motivation within the liquid-drop expansion.

To further assess the curvature-corrected liquid-drop formulation, we compare its predictions with experimental melting data for Pb and In nanoparticles from Refs. [45], [46]. A broader comparison of the size-dependent melting-point depression in Pb and In nanoparticles with theoretical models that do not include explicit curvature effects is available in Ref. [22].

For pancake-shaped nanoparticles, we first consider spherical geometry with diameter $d$. The corresponding expressions without and with the curvature correction are:

*Without curvature:*

$$\frac{T_{\text{m}}}{T_{\text{mb}}} = 1 - \frac{\beta}{d} = 1 - \frac{\beta}{6} A. \tag{23}$$

*With curvature:*

$$\frac{T_{\text{m}}}{T_{\text{mb}}} = 1 - \frac{\beta}{d} - \frac{\alpha}{d^2} = 1 - \frac{\beta}{6} A - \frac{\alpha}{36} A^2. \tag{24}$$

For cylindrical pancake-shaped nanoparticles of height $l$ and diameter $d$, the melting-temperature expressions without and with the curvature correction are as follows.

*Without curvature:*

$$\frac{T_{\text{m}}}{T_{\text{mb}}} = 1 - \frac{\beta'}{6} \left( \frac{2}{l} + \frac{4}{d} \right). \tag{25}$$

*With curvature:*

$$\frac{T_{\mathrm{m}}}{T_{\mathrm{mb}}} = 1 - \frac{\beta'}{6}\left(\frac{2}{l} + \frac{4}{d}\right) - \frac{\alpha'}{36}\left(\frac{2}{l} + \frac{4}{d}\right)^2. \tag{26}$$

For a thin wire of length $l$ and diameter $d$, where $l \gg d$, the melting temperature is given by:

*Without curvature:*

$$\frac{T_{\mathrm{m}}}{T_{\mathrm{mb}}} = 1 - \frac{2\beta'}{3d}. \tag{27}$$

*With curvature:*

$$\frac{T_{\mathrm{m}}}{T_{\mathrm{mb}}} = 1 - \frac{2\beta'}{3d} - \frac{4\alpha'}{9d^2}. \tag{28}$$

The size-dependent melting relation obtained without curvature corrections is qualitatively similar to the behaviour reported for thin nanowires by Gülseren *et al.* [49]. However, the predicted magnitude of the melting-point suppression differs. In the present formulation, the reduction in melting temperature for a thin wire is predicted to be two-thirds of that for a spherical nanoparticle of comparable size. By contrast, the molecular-dynamics simulations reported in Ref. [49] suggest a weaker effect, with the nanowire melting temperature suppressed by approximately one-half of the corresponding spherical value.

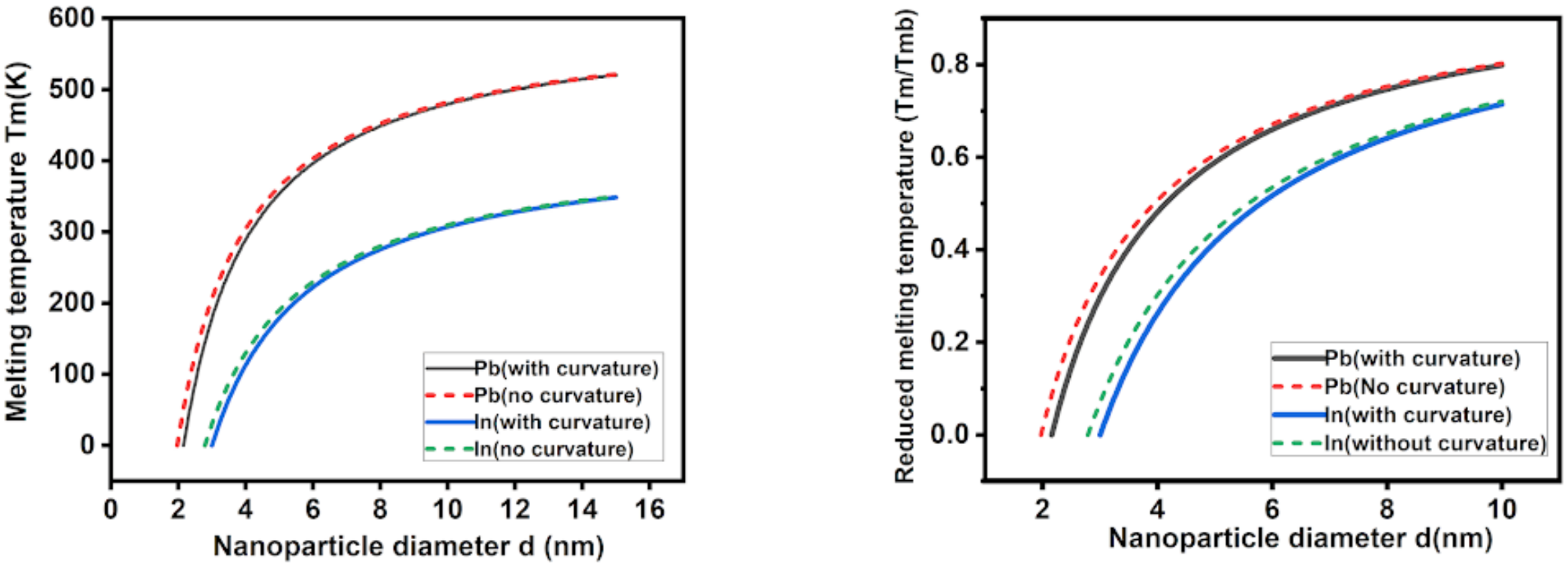

**Figure 2:** The left panel shows the absolute melting temperature ($T_{\mathrm{m}}$), and the right panel shows the reduced melting temperature ($T_{\mathrm{m}}/T_{\mathrm{mb}}$), as functions of diameter ($d$) for cylindrical Pb and In nanoparticles, respectively.

For a thin film of thickness $l$ and lateral dimension $d$, where $l \ll d$, the melting temperature is given by:

*Without curvature:*

$$\frac{T_{\mathrm{m}}}{T_{\mathrm{mb}}} = 1 - \frac{\beta'}{3l}. \tag{29}$$

*With curvature:*

$$\frac{T_{\mathrm{m}}}{T_{\mathrm{mb}}} = 1 - \frac{\beta'}{3l} - \frac{\alpha'}{9l^2}. \tag{30}$$

Figure 3 compares the melting behaviour of a thin Pb film with and without the curvature correction in the left panel. The right panel compares the surface-only prediction with the results reported in Ref. [22] and the experimental results of Ref. [18], as a function of inverse film thickness. The results indicate that the melting-temperature reduction in a thin film is governed primarily by its thickness, consistent with previously reported experimental observations [18].

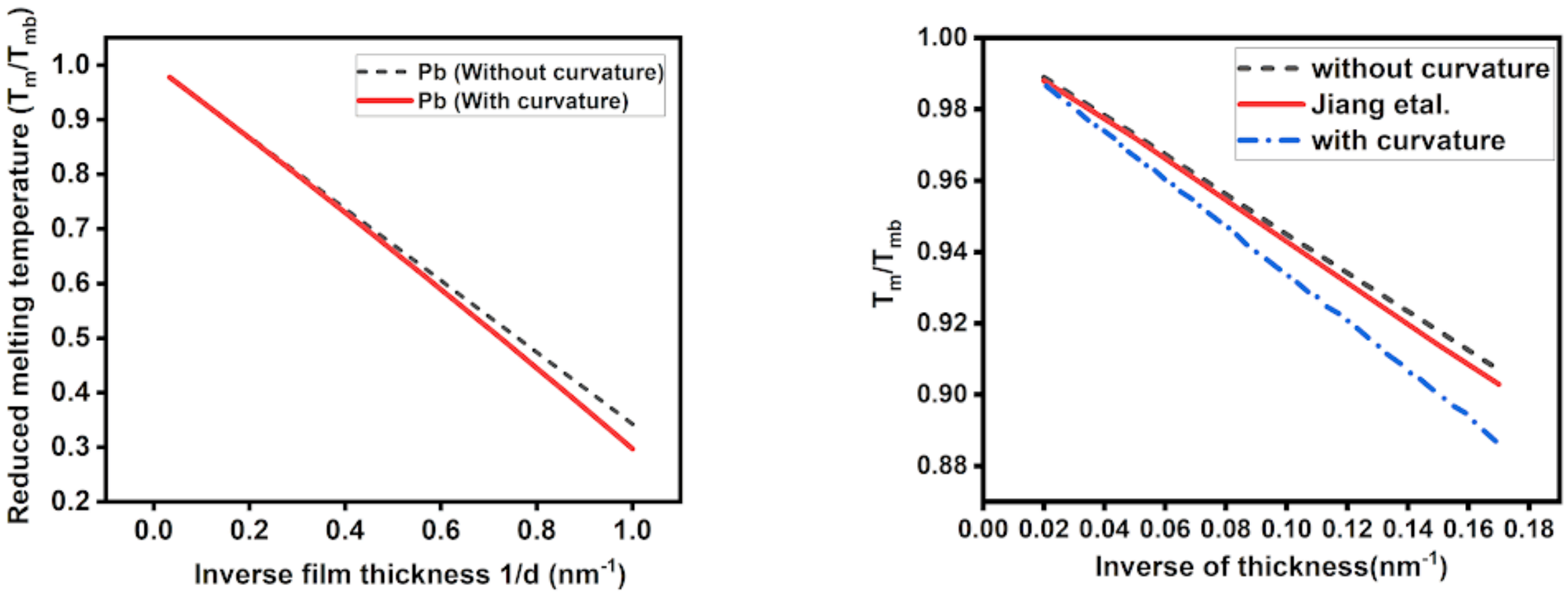

**Figure 3:** The left panel shows the melting behaviour of a thin Pb film with (solid curve) and without (dashed curve) the curvature correction as a function of inverse film thickness. The right panel compares the predictions with and without the curvature correction from Ref. [22] with the reported results (solid curve) of Ref. [18].

## 6. Superheating of Nanoparticles With Curvature Correction

The superheating of embedded nanoparticles arises from the competition among the nanoparticle's cohesive energy, its surface energy, and the interfacial interactions between the particle and the surrounding matrix. In the conventional liquid-drop model, superheating is attributed to complete wetting or strong epitaxial coupling between the nanoparticle and the matrix, which modifies the effective surface-energy contribution at the particle–matrix interface. When the matrix has a higher surface-energy parameter than the nanoparticle, the interaction with the matrix can stabilize the solid phase and raise the melting temperature above its bulk value [50].

However, the classical model accounts only for the surface-energy correction [24]–[26] and neglects curvature energy, which can become important for small particles, typically below 10 nm [36]. Embedded nanoparticles may exhibit substantial curvature because of their shape and/or confinement by the surrounding matrix. Curvature effects therefore modify the cohesive energy and influence both the possibility and the magnitude of superheating. A more complete description should consequently include both surface and curvature contributions.

For a free spherical nanoparticle, the cohesive energy per atom, including the curvature correction, can be written as

$$a_{v,d}^{(\text{free})} = a_v - a_s N^{-1/3} - a_c N^{-2/3}, \tag{31}$$

where $a_v$ is the bulk cohesive energy, $a_s = 4\pi r_a^2 \gamma$ is the surface-energy coefficient, and $a_c$ is the curvature-energy coefficient.

For a nanoparticle embedded in a matrix, surface atoms can interact with atoms of the surrounding matrix and may become partially or fully coordinated by them. In the present phenomenological description, these interactions are represented by an effective surface-energy parameter:

$$\gamma_{\text{eff}} = \gamma - a\,\gamma_M, \qquad \text{where} \quad 0 \leq a \leq 1. \tag{32}$$

Here, $\gamma$ denotes the effective surface-energy parameter of the free nanoparticle, while $\gamma_M$ denotes the corresponding parameter assigned to the embedding matrix within the present approximation. The dimensionless parameter $a \in [0, 1]$ represents the degree of interfacial correlation assumed in this phenomenological interpolation. The limiting values $a = 0$ and $a = 1$ correspond, respectively, to the free-particle limit and the maximum correlation allowed by the model. The parameter $a$ is not a direct measure of epitaxial registry, lattice matching, or the microscopic solid–solid interfacial free energy; these properties would require a more detailed description of the interface.

The effective quantity $\gamma_{\text{eff}}$ should not be interpreted as the microscopic solid–solid interfacial free energy. Instead, it is a phenomenological parameter that describes how particle–matrix interactions modify the surface-related contribution to the cohesive energy within the present simplified framework. Accordingly, Eq. (32) is not intended as a general thermodynamic expression for the microscopic solid–solid interfacial free energy. A rigorous description of the particle–matrix interface would require explicit treatment of adhesion, lattice mismatch, interfacial strain, chemical bonding, crystallographic orientation, surface or interface reconstruction, and other microscopic effects.

Replacing $\gamma$ with $\gamma_{\text{eff}}$ in the cohesive-energy expression gives

$$a_{v,d} = a_v - a_s^{(\text{eff})} N^{-1/3} - a_c^{(\text{eff})} N^{-2/3}, \tag{33}$$

where the effective surface-energy coefficient is given by

$$a_s^{(\text{eff})} = 4\pi r_a^2 \gamma_{\text{eff}} = 4\pi r_a^2 (\gamma - a\gamma_M), \tag{34}$$

where $r_a$ denotes the atomic radius. Within the same phenomenological treatment, the curvature contribution can be represented by an effective curvature-energy coefficient,

$$a_c^{(\text{eff})} = \frac{a_3^{(\text{eff})}}{r_a} = \frac{a_3 - a\,a_{3M}}{r_a}, \tag{35}$$

where $a_3$ and $a_{3M}$ denote the curvature-energy parameters associated with the nanoparticle and the matrix, respectively. Equation (35) should likewise be interpreted as a phenomenological parameterization of how the surrounding matrix modifies the curvature contribution, rather than as a microscopic theory of curvature-dependent interfacial free energy. This expression is an assumed phenomenological interpolation; it is not a derivation of interfacial curvature energy from microscopic bonding.

### 6.1. Curvature-Corrected Melting Temperature for Embedded Nanoparticles

Using Tateno's relation, which states that melting temperature is proportional to cohesive energy per atom [40],

$$T_{\mathrm{m}} \propto a_{\mathrm{v,d}}, \tag{36}$$

the curvature-corrected size-dependent melting temperature becomes

$$\frac{T_{\mathrm{m}}}{T_{\mathrm{mb}}} = 1 - \frac{\beta_{\mathrm{eff}}}{d} - \frac{\alpha_{\mathrm{eff}}}{d^2}, \tag{37}$$

where

$$\beta_{\mathrm{eff}} = \frac{6n_0(\gamma - a\gamma_{\mathrm{M}})}{S\,T_{\mathrm{mb}}}, \qquad \alpha_{\mathrm{eff}} = \frac{4(a_3 - a\,a_{3\mathrm{M}})r_{\mathrm{a}}}{S\,T_{\mathrm{mb}}}. \tag{38}$$

Here, $S$ is the empirical constant relating cohesive energy and bulk melting temperature, $n_0$ is the atomic number density, and $a_3$ is the curvature-energy coefficient defined through the curvature integral.

Fig. 4 shows the calculated melting temperature of Pb and In nanoparticles embedded within an Al matrix as a function of particle diameter, based on the extended liquid-drop model. The results are shown for both the surface-energy-only formulation ("without curvature") and the full model incorporating curvature-energy corrections. Embedding in a higher-surface-energy Al host leads to a pronounced superheating of the nanoparticles, with melting temperatures significantly exceeding the respective bulk values (indicated by horizontal reference lines). Curvature contributions introduce an additional size-dependent modulation that is most prominent at small diameters, while both formulations converge toward bulk behavior at larger sizes. The comparison highlights the competing roles of surface stabilization and curvature-induced softening in determining the thermal stability of embedded nanoscale systems. Comparison of experimental size-dependent superheating of In and Pb nanoparticles embedded in Al matrix with different models can be seen from Ref. [22].

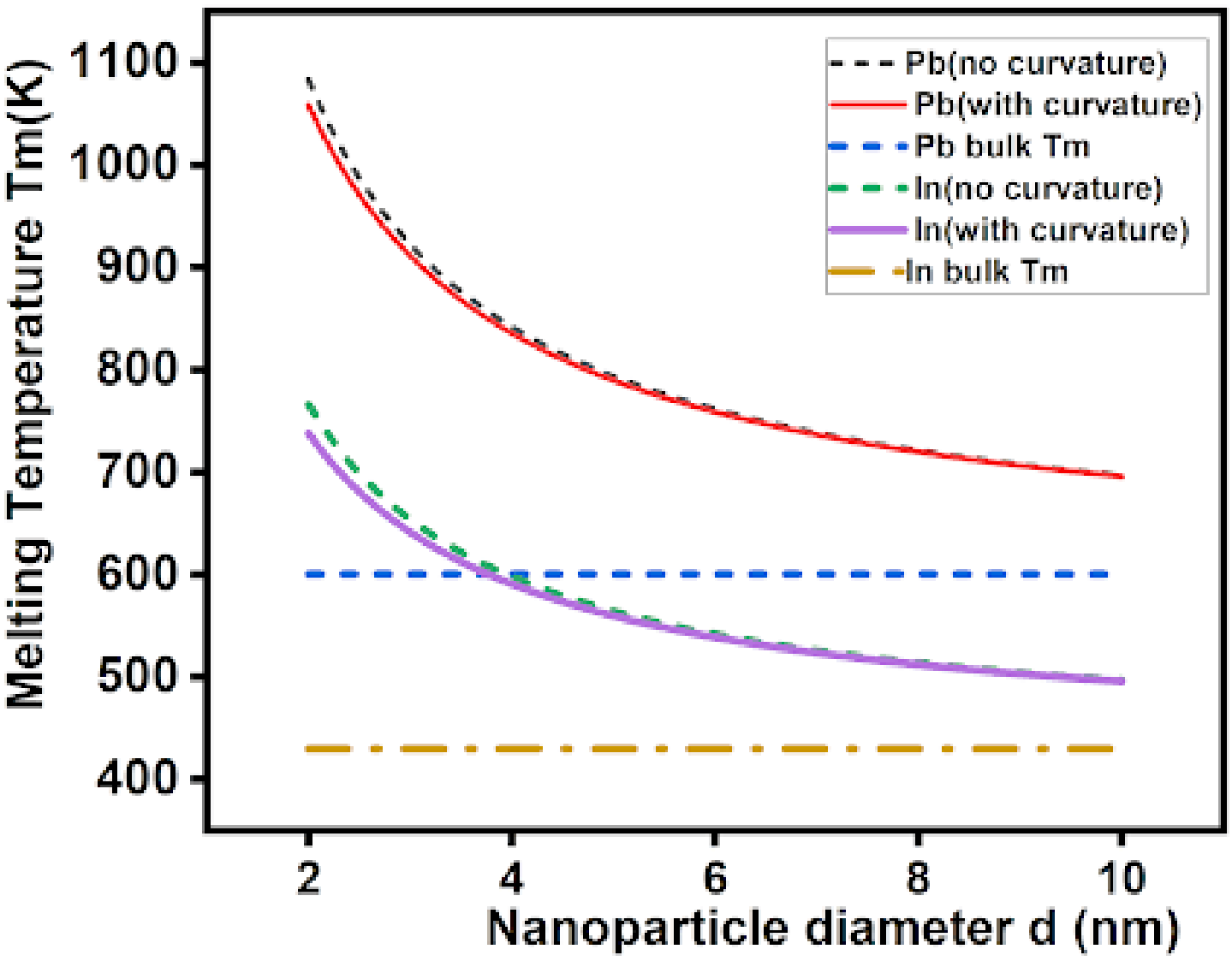

**Figure 4:** Displays the melting temperature of Pb and In nanoparticles embedded in an Al matrix versus nanoparticle diameter, comparing predictions with and without curvature corrections against bulk melting temperatures.

## 6.2. Physical Interpretation of Melting Behaviour in Embedded Nanoparticles

The melting behaviour of nanoparticles embedded in a host matrix differs substantially from that of free nanoparticles due to the presence of interfacial bonding and matrix–particle coupling. In such systems, the surface and curvature energies jointly determine whether the melting point is suppressed or enhanced relative to the bulk.

The linear surface term, $\beta_{\text{eff}}/d$, governs the dominant trend in size-dependent melting:

- If $\gamma_{\text{M}} > \gamma$ (i.e., the matrix possesses a higher surface energy), then the effective coefficient becomes $\beta_{\text{eff}} < 0$. This condition favours *superheating* of the embedded nanoparticle [51].
- If $\gamma_{\text{M}} < \gamma$, then $\beta_{\text{eff}} > 0$, resulting in *melting-point depression*, analogous to the behaviour of free nanoparticles [50].

In contrast, the curvature term, $\alpha_{\text{c}}/d^2$, is always positive because curvature intrinsically reduces cohesive binding. Consequently:

- The curvature contribution always acts to *suppress* superheating.
- At sufficiently small diameters, the curvature term dominates, making superheating physically impossible.

For the parameterization adopted in this section, the effective curvature coefficient is assumed to be positive. Under this assumption, the curvature term lowers the predicted transition temperature and opposes the surface-driven superheating contribution. The resulting competition places a lower size limit on superheating within the present model. This conclusion is conditional on the assumed sign and magnitude of the effective curvature coefficient; it is not a universal result for all embedded nanoparticles or curved interfaces. For other interface geometries or materials, the sign and magnitude of the curvature contribution may differ because of the interfacial free energy, matrix–particle interactions, and the convention used to define curvature. Such cases require a separate evaluation rather than an automatic application of the positive-curvature approximation.

### 6.3. Condition for Superheating with Curvature Correction

Superheating requires that the melting temperature exceed the bulk value, $T_{\mathrm{m}} > T_{\mathrm{mb}}$. Using the generalised melting relation, the condition becomes

$$\frac{\beta_{\mathrm{eff}}}{d} + \frac{\alpha_{\mathrm{c}}}{d^2} < 0. \tag{39}$$

Since $\alpha_{\mathrm{c}} > 0$, this inequality can only be satisfied when:

1. $\beta_{\mathrm{eff}} < 0$, which implies $\gamma_{\mathrm{M}} > \gamma$, and
2. the particle diameter is sufficiently large, such that $d \gg \alpha_{\mathrm{c}} / |\beta_{\mathrm{eff}}|$.

Therefore:

- Large embedded nanoparticles may exhibit superheating.
- Very small nanoparticles may not superheat, due to strong curvature-induced cohesive softening.
- Strong epitaxial correlation ($a \to 1$) increases the maximum degree of superheating attainable.

### 6.4. Predictions of the Curvature-Corrected Model

**Existence of an Upper Limit to Superheating:** The curvature contribution introduces a size-dependent suppression of the melting temperature. As a result, the maximum possible superheating is bounded, and disappears completely when the nanoparticle diameter falls below the critical value

$$d_{\mathrm{crit}}^{(\mathrm{superheat})} \approx \frac{\alpha_{\mathrm{c}}}{|\beta_{\mathrm{eff}}|}. \tag{40}$$

**Enhanced Dependence on Matrix Properties:** Because the effective surface term $\beta_{\mathrm{eff}}$ competes with curvature, a matrix with significantly higher surface energy than the particle ($\gamma_{\mathrm{M}} \gg \gamma$) can produce substantial superheating, but only over a restricted size range.

**Influence of Geometry:** Curvature is strongly geometry dependent:

- In nanowires, curvature scales approximately as $1/(R\,\ell)$, leading to a pronounced suppression of superheating.
- In thin films, curvature effects are weak, so superheating is more readily achieved.

**Requirement of Epitaxial Correlation:** At very small diameters ($d < 10$ nm), significant superheating can only occur when the particle exhibits nearly perfect epitaxy with the matrix [11]. This arises because curvature softening overwhelms the stabilising influence of surface energy mismatches unless atomic alignment is strong.

### 6.5. Generalised Expression for Embedded Nanoparticles

For an embedded particle with epitaxial correlation $a \in [0, 1]$ and matrix surface energy $\gamma_{\mathrm{M}}$, the surface term in the melting equation is modified via $\gamma \rightarrow (\gamma - a\gamma_{\mathrm{M}})$. This leads to the generalised melting relation

$$\frac{T_{\mathrm{m}}}{T_{\mathrm{mb}}} = 1 - \frac{\beta}{d} \left(1 - a \frac{\gamma_{\mathrm{M}}}{\gamma}\right) - \frac{\alpha}{d^2}. \tag{41}$$

If the matrix stabilises the surface sufficiently such that $a\gamma_{\mathrm{M}} > \gamma$, then the linear term becomes negative and superheating is possible. However, curvature imposes a lower bound on particle size. Superheating occurs only when $-\beta_{\mathrm{emb}}/d - \alpha/d^2 > 0$, with $\beta_{\mathrm{emb}} = \beta(1 - a\gamma_{\mathrm{M}}/\gamma) < 0$. Solving for the minimum size yields

$$d_{\mathrm{min}} = \frac{\alpha}{-\beta_{\mathrm{emb}}} = \frac{\alpha}{\beta\,(a\gamma_{\mathrm{M}}/\gamma - 1)}. \tag{42}$$

This expression quantifies the curvature-limited size threshold below which superheating cannot occur, even in strongly bonded or epitaxially matched systems.

## 7. Discussion

It is well established that the size dependence of nanoparticle melting is initiated by surface effects [17], [52]. Molecular-dynamics simulations further support this interpretation, showing that melting in a nanowire begins at the curved outer surface rather than at the flat end facets [49]. At a free surface, atoms have fewer nearest neighbours than atoms in the interior. Consequently, the surface region becomes thermally disordered at a lower temperature, while the particle interior may retain its crystalline order. This mechanism, commonly known as surface-induced melting, becomes increasingly important as particle size decreases and can therefore lower the effective melting temperature.

The present model extends the classical liquid-drop interpretation by incorporating both surface and curvature contributions into the description of finite systems. Unlike earlier formulations that considered only the surface-to-volume contribution, the present approach includes a curvature term, $\alpha/d^2$ for spherical particles, together with the corresponding geometry-dependent terms for other configurations. This higher-order correction modifies the cohesive-energy description at small sizes. Within the present phenomenological framework, the curvature contribution represents an additional size-dependent energetic correction associated with particle-surface geometry. Consequently, the model predicts a nonlinear size dependence of the melting or effective transition temperature, which becomes increasingly pronounced as particle size decreases. The correction is particularly relevant in the small-size regime, where the curvature contribution may become comparable to the surface contribution.

The relative importance of the surface and curvature contributions also depends on particle geometry. For spherical nanoparticles, both terms contribute because the surface is curved, giving a combined dependence on $1/d$ and $1/d^2$. For cylindrical nanowires, the curvature contribution arises primarily from the curved lateral surface, whereas the flat end surfaces contribute through the surface term. In the limiting case of thin films with predominantly planar surfaces, the curvature contribution is expected to be small, and the size dependence is governed primarily by the inverse film thickness.

**Table 6: Comparison of the surface and curvature contributions in the model of Nanda *et al.* [22] and in the present model.**

| Model | Surface term | Curvature term | Interpretation |
|---|:---:|:---:|---|
| Nanda *et al.* | $\beta/d$ | — | Surface contribution |
| Present model | $\beta/d$ | $\alpha/d^2$ | Surface and curvature contributions |
| Difference | — | $\alpha/d^2$ | Higher-order correction |

The comparison with Nanda *et al.* [22] isolates the effect of introducing the explicit $\alpha/d^2$ contribution into the surface-dominated size dependence. This comparison tests the consequences of the additional term within the adopted liquid-drop formulation; it does not establish that all curvature-dependent interfacial effects can be represented by a single coefficient. Moreover, a reduction in RMSE alone does not demonstrate the microscopic validity of the assumed curvature-energy relation. The physical interpretation therefore depends on both the statistical comparison and independent justification of the curvature coefficient.

The limitations of a surface-only description become increasingly important at small particle sizes, where curvature may provide an additional contribution to the surface-related energetics. In the comparison with the formulation of Nanda *et al.* [22], the surface-only model contains the $\beta/d$ term, whereas the present model also includes the curvature correction $\alpha/d^2$, as summarized in Table 6. For the datasets considered here, including the curvature term reduces the RMSE for Pb nanoparticles from 0.1051 to 0.0983, an improvement of approximately 6.47%. For In nanoparticles, the RMSE decreases from 0.1402 to 0.1352, corresponding to an improvement of approximately 3.52%. These results indicate that the curvature-corrected formulation provides a modest improvement in agreement with the available experimental data for the systems considered, particularly in the smaller-particle-size regime. However, the magnitude of this improvement should be regarded as material- and dataset-dependent, rather than as evidence that the curvature-corrected model is universally superior.

For the Pb and In datasets considered here, the curvature-corrected formulation produces a modest reduction in RMSE relative to the surface-only description. This reduction indicates improved numerical agreement for the datasets examined, but its statistical significance and robustness depend on the number of observations, the uncertainty in the fitted coefficients, and the treatment of model complexity. The curvature correction should therefore be regarded as a physically motivated extension whose quantitative advantage requires assessment for each material and dataset.

For embedded nanoparticles, the size dependence is more complex because the particle interacts with the surrounding matrix, which modifies the effective surface contribution. In the phenomenological treatment adopted here, this modification is represented by an effective surface-energy parameter that depends on the degree of interfacial correlation. When the matrix provides sufficient interfacial stabilization, the surface contribution can raise the effective transition temperature and may lead to superheating relative to that of the corresponding free nanoparticle. The curvature contribution introduces an additional size-dependent correction that becomes increasingly important as the particle size decreases. Thus, the extent of superheating in embedded nanoparticles is governed by the competition between matrix-induced surface stabilization and curvature-related energetic effects.

Taken together, the present framework provides a common phenomenological description of several size-dependent trends: (i) melting-temperature suppression in free nanoparticles; (ii) possible superheating of embedded nanoparticles when particle–matrix interactions provide sufficient stabilization; (iii) variations in the degree of superheating among different particle–matrix combinations; and (iv) a weakening of the stabilizing effect at sufficiently small particle sizes, where the curvature contribution becomes increasingly important. For the specific systems and experimental datasets examined in this work, the calculated trends are consistent with the observed size dependence. Nevertheless, these comparisons depend on the effective surface and curvature parameters used in the model and should not be interpreted as a complete microscopic description of the particle–matrix interface.

From an applications perspective, the predicted reduction in thermal stability at small particle sizes may be relevant to low-temperature processing, nanoparticle-assisted sintering, and the fabrication of thin films and nanoparticle-based materials. Similarly, modifying particle size and particle–matrix interactions may provide a means of controlling thermal stability during processing. The curvature contribution further emphasizes that the thermal behaviour of very small nanoparticles may differ substantially from predictions based on a surface-only model.

Overall, the curvature-corrected liquid-drop formulation provides a phenomenological framework for describing the leading surface and curvature contributions to size-dependent thermal stability in spherical nanoparticles, cylindrical nanowires, and thin-film geometries. Its principal contribution is the explicit inclusion of a higher-order curvature term, which allows the relative roles of surface and curvature effects to be examined within a common continuum framework. However, its applicability at very small length scales remains subject to limitations arising from the continuum approximation, the use of effective surface and curvature parameters, and the absence of explicit atomistic descriptions of coordination, surface reconstruction, and interfacial structure.

# 8. Conclusion

In this work, we have examined a curvature-corrected liquid-drop formulation for describing the leading size dependence of thermal stability in nanoparticles. By incorporating an explicit curvature contribution into the cohesive-energy expansion, the model yields a $1/d + 1/d^2$ dependence for spherical particles, together with corresponding geometry-dependent expressions for cylindrical and other idealized configurations.

For Pb and In nanoparticles, the curvature-corrected formulation produces a modest reduction in the root-mean-square error (RMSE) relative to the surface-only description for the datasets considered. This improvement should be assessed in conjunction with the number of observations, parameter uncertainties, and a statistical comparison of the two models. The reduction in RMSE alone does not establish the universal superiority of the curvature-corrected formulation.

The curvature-energy coefficient is estimated using an empirical relation between curvature and bulk cohesive-energy contributions. The applicability of this relation depends on the material under consideration and on the definitions of the underlying energetic quantities. Extending the relation to materials outside the original calibration set, particularly complex oxides, introduces additional uncertainty.

For embedded nanoparticles, the interaction with the matrix is represented by an effective interfacial correlation parameter. Within the assumptions of the model, this parameterization illustrates the competition between surface-related stabilization and curvature-induced corrections. However, it does not constitute a microscopic theory of solid–solid interfacial free energy. The sign and magnitude of the curvature contribution must therefore be interpreted according to the convention adopted here and should not be generalized to all curved interfaces.

The principal limitations of the present framework arise from its use of effective surface and curvature parameters, the empirical calibration relating cohesive energy to temperature, the continuum approximation, and the absence of an explicit atomistic description of surface reconstruction, coordination distributions, and interfacial structure. Future work should combine improved experimental datasets with atomistic simulations and independent determinations of curvature-dependent energetics to establish the quantitative range of validity of the model.

# Acknowledgment

We want to thank Prof. K. K. Nanda for critical reading and suggestions and Prof. S. D. Mohanti for constructive suggestion, presentation and fruitful discussion.

# Appendix A. Curvature Energy for Spherical and Cylindrical Nanoparticles

## A.1. Curvature Energy for Spherical Nanoparticles

The curvature energy for spherical nanoparticles of radius $r$ is given by

$$E_{\mathrm{c}} = a_3 \, N^{1/3} \, B_{\kappa}, \tag{A1}$$

where

$$B_\kappa = \frac{N^{-1/3}}{8\pi r_a} \int_S \left(\frac{1}{R_1} + \frac{1}{R_2}\right) \mathrm{d}S = \frac{N^{-1/3}}{8\pi r_a} \int_S 2H \, \mathrm{d}S. \tag{A2}$$

For a spherical surface, $2H = 1/R_1 + 1/R_2$ with $R_1 = R_2 = r$, giving $2H = 2/r \Rightarrow H = 1/r$. Substituting into the curvature integral,

$$B_\kappa = \frac{N^{-1/3}}{8\pi r_a} \int_S \frac{2}{r} \, \mathrm{d}S = \frac{N^{-1/3}}{8\pi r_a} \int_0^{2\pi} \mathrm{d}\varphi \int_0^{\pi} \frac{2}{r} \, r^2 \sin\theta \, \mathrm{d}\theta = \frac{N^{-1/3}}{8\pi r_a} (8\pi r) = \frac{N^{-1/3}}{r_a} \, r. \tag{A3}$$

Therefore, $E_c = a_3 N^{1/3} \, (r \, N^{-1/3} / r_a) = a_3 r / r_a$. Since the number of atoms scales as $N \propto R^3$, we have $E_c \propto R \propto N^{1/3}$, yielding

$$E_c = \frac{a_3 \, N^{1/3}}{r_a}. \tag{A4}$$

This is the same scaling found in nuclear liquid-drop models and electron–hole liquids, illustrating the geometric scaling adopted in the present model. For spherical nanoparticles, the curvature contribution becomes significant at small radii, enhancing the destabilization due to surface effects and strongly influencing size-dependent melting.

## A.2. Curvature Energy for Cylindrical Nanoparticles

For cylindrical nanoparticles (nanowires) of radius $r$ and length $\ell$, the surface consists of a curved cylindrical wall and two flat circular caps. The flat caps have zero curvature ($H = 0$), while the cylindrical wall has curvature determined by $R_1 = \infty$ and $R_2 = r$, giving $2H = 1/r \Rightarrow H = 1/(2r)$. Integrating over the limits $\varphi : 0 \rightarrow 2\pi$, $r : 0 \rightarrow r$, and $z : 0 \rightarrow \ell$,

$$B_\kappa = \frac{N^{-1/3}}{8\pi r_a} \int_S \frac{1}{r} \, (r \, \mathrm{d}\varphi \, \mathrm{d}z + r \, \mathrm{d}\varphi \, \mathrm{d}r) = \frac{N^{-1/3}}{8\pi r_a} (2\pi)(r + \ell) = \frac{N^{-1/3}}{4 r_a} (r + \ell). \tag{A5}$$

Therefore, $E_c = (a_3 / 4r_a)(r + \ell)$. For the special case $r = \ell$, $E_c = a_3 r / (2r_a)$. Since $N \propto R^3$, the curvature energy scales as $E_c \propto R \propto N^{1/3}$, giving

$$E_c = \frac{a_3 \, N^{1/3}}{2r_a}. \tag{A6}$$

## Appendix B. Derivation of Cohesive Energy

For spherical nanoparticles, $a_{v,d} = a_v - 4\pi r_a^2 \gamma / N^{1/3} - a_3/(r_a N^{2/3}) = a_v - a_s N^{-1/3} - a_c N^{-2/3}$. For cylindrical nanoparticles, $a_{v,d} = a_v - 4\pi r_a^2 \gamma / N'^{1/3} - a_3/(2 r_a N'^{2/3}) = a_v - a_s N'^{-1/3} - a_c N'^{-2/3}$. Here, $a_v$ denotes the cohesive energy of the bulk material, while $r_a$ is the effective atomic radius obtained from the atomic volume $V_0 = 4\pi r_a^3/3$. The resulting expression is formally analogous to the binding energy per nucleon in the nuclear liquid-drop model [53] and size-dependent lattice contraction studies [54].

The number of atoms contained in a spherical nanoparticle of diameter $d$ is given by $N = V_{np}/V_0 = d^3/(2r_a)^3$, where $V_{np} = (4/3)\pi(d/2)^3$ and $V_0 = (4/3)\pi r_a^3$. Substituting into the cohesive-energy expression gives

$$a_{v,d} = a_v - \frac{6V_0\gamma}{d} - \frac{4r_a a_3}{d^2}. \tag{B1}$$

For cylindrical nanoparticles with $\ell = r$ and $r = d/2$, $N' = V_{np}/V_0 = 3d^3/(32r_a^3)$, where $V_{np} = \pi(d/2)^3$. Substituting into the cohesive-energy expression gives

$$a_{v,d} = a_v - \frac{6.6V_0\gamma}{d} - \frac{2.44r_a a_3}{d^2}. \tag{B2}$$

## Appendix C. Derivation of Melting Relation

**For Spherical Nanoparticles:** Using Eqs. (17), (18), and (B1), we obtain $a_v - a_{v,d} = 0.0005736\ (T_{mb} - T_m)$. Therefore,

$$\frac{6V_0\gamma}{d} + \frac{4r_a a_3}{d^2} = 0.0005736\ (T_{mb} - T_m) \quad \Rightarrow \quad \frac{T_m}{T_{mb}} = 1 - \frac{\beta}{d} - \frac{\alpha}{d^2}, \tag{C1}$$

where $\beta = 6V_0\gamma\ /\ (0.0005736\ T_{mb})$ and $\alpha = 4r_a a_3\ /\ (0.0005736\ T_{mb})$.

**For Cylindrical Nanoparticles:** Similarly, from Eq. (B2),

$$\frac{6.6V_0\gamma}{d} + \frac{2.44r_a a_3}{d^2} = 0.0005736\ (T_{mb} - T_m) \quad \Rightarrow \quad \frac{T_m}{T_{mb}} = 1 - \frac{\beta'}{d} - \frac{\alpha'}{d^2}, \tag{C2}$$

where $\beta' = 6.6V_0\gamma\ /\ (0.0005736\ T_{mb})$ and $\alpha' = 2.44r_a a_3\ /\ (0.0005736\ T_{mb})$.

**For Pancake-Shaped Nanoparticles:** Writing the formula in terms of the surface-to-volume ratio $A = \text{S.A}/V$, for spherical geometry of diameter $d$ we have $A = 6/d$, so $T_{\text{m}}/T_{\text{mb}} = 1 - (\beta/6)A$ without curvature and $T_{\text{m}}/T_{\text{mb}} = 1 - (\beta/6)A - (\alpha/36)A^2$ with curvature. For cylindrical geometry of height $l$ and diameter $d$, $V = \pi(d/2)^2 l$ and $\text{S.A} = 2\pi(d/2)^2 + 2\pi(d/2)l$, giving $A = 2/l + 4/d$. Substituting into $T_{\text{m}}/T_{\text{mb}} = 1 - (\beta'/6)A - (\alpha'/36)A^2$ yields

$$\frac{T_{\text{m}}}{T_{\text{mb}}} = 1 - \frac{\beta'}{6} \left(\frac{2}{l} + \frac{4}{d}\right) - \frac{\alpha'}{36} \left(\frac{2}{l} + \frac{4}{d}\right)^2. \tag{C3}$$

## References

1. P. N. Pawlow, Über die Abhängigkeit des Schmelzpunktes von der Oberflächenenergie eines festen Körpers, *Zeitschrift für Physikalische Chemie* **65**, 545–548 (1909).
2. K. K. Nanda, S. N. Sahu, and S. N. Behera, Size-dependent melting of nanoparticles: Hundred years of thermodynamic model, *Pramana – Journal of Physics* **72**, 617–628 (2009). doi: 10.1007/s12043-009-0076-1.
3. A. Al Rsheed, The size and shape effects on the melting point of nanoparticles, *Nanomaterials* **11**, 2916 (2021). doi: 10.3390/nano11112916.
4. A. van Teijlingen *et al.*, Size-dependent melting point depression of nickel nanoparticles, *Nanoscale Advances* **2**, NA00153H (2020). doi: 10.1039/d0na00153h.
5. M. Liu *et al.*, Size-dependent melting behavior of colloidal In, Sn and Bi nanoparticles, *Scientific Reports* **5**, 16353 (2015). doi: 10.1038/srep16353.
6. Ph. Buffat and J.-P. Borel, Size effect on the melting temperature of gold particles, *Physical Review A* **13**, 2287–2298 (1976). doi: 10.1103/PhysRevA.13.2287.
7. H. W. Sheng, K. Lu, and E. Ma, Melting of embedded Pb nanoparticles monitored using high-temperature in situ XRD, *Nanostructured Materials* **10**, 865 (1998).
8. Q. Jiang, Z. Zhang, and J. C. Li, Superheating of nanocrystals embedded in matrix, *Chemical Physics Letters* **322**, 549 (2000).
9. J. Daeges, H. Gleiter, and J. H. Perepezko, Superheating of metal crystals, *Physics Letters A* **119**, 79–82 (1986). doi: 10.1016/0375-9601(86)90418-4.
10. H. W. Sheng, G. Ren, L. M. Peng, Z. Q. Hu, and K. Lu, Superheating and melting-point depression of Pb nanoparticles embedded in Al matrices, *Philosophical Magazine Letters* **73**, 179 (1996).
11. H. W. Sheng, G. Ren, L. M. Peng, Z. Q. Hu, and K. Lu, Epitaxial dependence of the melting behavior of In nanoparticles embedded in Al matrices, *Journal of Materials Research* **12**, 119 (1997).
12. P. R. Couchman and W. A. Jesser, Thermodynamic theory of size dependence of melting temperature in metals, *Nature* **269**, 481 (1977).
13. T. Castro, R. Reifenberger, E. Choi, and R. P. Andres, Size-dependent melting temperature of individual nanometer-sized metallic clusters, *Physical Review B* **42**, 8548 (1990).
14. A. N. Goldstein, C. M. Echer, and A. P. Alivisatos, Melting in semiconductor nanocrystals, *Science* **256**, 1425 (1992).
15. K. J. Hanszen, Theoretische Untersuchungen über den Schmelzpunkt kleiner Kügelchen: Ein Beitrag zur Thermodynamik der Grenzflächen, *Zeitschrift für Physik* **157**, 523 (1960).
16. M. Wautelet, On the shape dependence of the melting temperature of small particles, *Physics Letters A* **246**, 341 (1998).
17. H. Sakai, Surface-induced melting of small particles, *Surface Science* **351**, 285 (1996).
18. Q. Jiang *et al.*, Thermal stability of crystalline thin films, *Thin Solid Films* **312**, 357 (1998).
19. L. J. Lewis and J.-L. Barrat, Melting of metallic clusters, *Physical Review B* **50**, 1775–1780 (1994).

20. H. Haberland, T. Hippler, J. Donges, O. Kostko, M. Schmidt, and B. von Issendorff, Melting of sodium clusters: Where do the magic numbers come from?, *Physical Review Letters* **94**, 035701 (2005). doi: 10.1103/PhysRevLett.94.035701.
21. Z. Zhang, Z. C. Li, and Q. Jiang, Size-dependent and dimension-dependent thermodynamic properties, melting point depression, or cohesive energy of low-dimensional nanostructures and nanocrystals, *Journal of Physics D: Applied Physics* **33**, 2653 (2000).
22. K. K. Nanda, S. N. Sahu, and S. N. Behera, Liquid-drop model for the size-dependent melting of low-dimensional systems, *Physical Review A* **66**, 013208 (2002). doi: 10.1103/PhysRevA.66.013208.
23. P. Chhapadia, D. J. Steigmann, and R. W. Ogden, Curvature-dependent surface energy and its implications for nanostructures, *International Journal of Solids and Structures* **48**, 1950–1959 (2011). doi: 10.1016/j.ijsolstr.2011.03.005.
24. G. Wilde, Structural phase transformations in nanoscale systems, *Advanced Engineering Materials* **23**, 2001387 (2021). doi: 10.1002/adem.202001387.
25. X. Sui, Y. Cui, S. Qin, and C. Dong, The influence of boundary scattering phase shift on melting behavior of nanoparticles, *Physica E: Low-dimensional Systems and Nanostructures* **147**, 115564 (2023). doi: 10.1016/j.physe.2022.115564.
26. N. V. Alekseechkin, Thermodynamic theory of curvature-dependent surface tension: Tolman's theory revisited, *Langmuir* **40**, 6834–6846 (2024). doi: 10.1021/acs.langmuir.3c03747.
27. J. H. Rose, J. P. Vary, and J. R. Smith, Nuclear equation of state from scaling relations for solids, *Physical Review Letters* **53**, 344 (1984).
28. P. Möller, J. R. Nix, W. D. Myers, and W. J. Swiatecki, Nuclear ground-state masses and deformations, *Atomic Data and Nuclear Data Tables* **59**, 185–381 (1995).
29. B. J. Block, S. K. Das, M. Oettel, P. Virnau, and K. Binder, Curvature dependence of surface free energy of liquid drops and bubbles: A simulation study, *The Journal of Chemical Physics* **133**, 154702 (2010). doi: 10.1063/1.3493556.
30. C. M. Yang, M. W. Chen, G. J. Zheng, *et al.*, Melting of micro/nanoparticles considering anisotropy of surface energy, *Scientific Reports* **11**, 19297 (2021). doi: 10.1038/s41598-021-98704-3.
31. M. A. Jabbareh, A unified bond energy model for size-dependent melting temperature of freestanding and embedded nanomaterials, *Solid State Communications* **355**, 114923 (2022). doi: 10.1016/j.ssc.2022.114923.
32. I. D. Arellano-Ramirez, E. A. Hincapie Ladino, and E. Restrepo-Parra, Effect of aluminum nanoparticle size on phase transitions: A molecular dynamics study, *Indian Journal of Physics* **97**, 4247–4252 (2023). doi: 10.1007/s12648-023-02759-z.
33. H. Sheng, B. Xiao, and X. Jiang, Modeling the melting temperature of semiconductor nanocrystals, *Chemical Physics Letters* **856**, 141659 (2024). doi: 10.1016/j.cplett.2024.141659.
34. R. C. Tolman, The effect of droplet size on surface tension, *The Journal of Chemical Physics* **17**, 333–337 (1949). doi: 10.1063/1.1747247.
35. J. H. Rose, J. R. Smith, and J. Ferrante, Universal features of bonding in metals, *Physical Review B* **28**, 1835 (1983).
36. G. Guisbiers, Advances in thermodynamic modelling of nanoparticles, *Advances in Physics: X* **4**, 1630813 (2019). doi: 10.1080/23746149.2019.1668299.
37. Ph. Cahuzac, C. Bréchignac, H. Busch, and J. Leygnier, Experimental and theoretical analysis of neutral and charged lithium cluster evaporation, dissociation dynamics, and surface-to-volume energy evaluations, *The Journal of Chemical Physics* **101**, 6992 (1994).
38. U. Näher, S. Bjørnholm, S. Frauendorf, F. Garcias, and C. Guet, Fission of metal clusters, *Physics Reports* **285**, 245 (1997).
39. J. Borggreen, K. Hansen, F. Chandezon, T. Døssing, M. Elhajal, and O. Echt, Absolute separation energies for Na clusters, *Physical Review A* **62**, 013202 (2000).
40. J. Tateno, An empirical relation on the melting temperature of some ionic crystals, *Solid State Communications* **10**, 61 (1972).

41. B. Szigeti, Compressibility and absorption frequency of ionic crystals, *Proceedings of the Royal Society A* **204**, 51 (1950).
42. K. K. Nanda, Size-dependent melting of small particles: A classical approach, *European Journal of Physics* **19**, 471 (1998).
43. C. Kittel, *Introduction to Solid State Physics*, 5th ed. (Wiley, New York, 1976).
44. W. A. Harrison, *Electronic Structure and the Properties of Solids* (Freeman, San Francisco, 1980).
45. C. J. Coombes, The melting of small particles, *Journal of Physics F: Metal Physics* **2**, 441 (1972).
46. J. Fócza, A. Barna, and P. B. Barna, Formation processes of vacuum-deposited indium films and thermodynamical properties of submicroscopic particles observed by in situ electron microscopy, *Journal of Vacuum Science and Technology* **6**, 472 (1969).
47. M. Wautelet, Size-dependent melting behavior of small particles and nanoparticles, *Journal of Physics D: Applied Physics* **24**, 343 (1991).
48. M. Wautelet, Size effect on the melting (or disordering) temperature of small particles, *Solid State Communications* **74**, 1237–1239 (1990). doi: 10.1016/0038-1098(90)90314-2.
49. O. Gülseren, F. Ercolessi, and E. Tosatti, Premelting of thin wires, *Physical Review B* **51**, 7377 (1995).
50. W. H. Qi and M. P. Wang, Size- and shape-dependent superheating of nanoparticles embedded in a matrix, *Materials Science and Engineering A* **410–411**, 303–308 (2005). doi: 10.1016/j.msea.2005.08.046.
51. H. Wang and H. Zhu, Melting of Pb nanocrystals embedded in Al, Si, and Cu matrices, *Nanoscale Research Letters* **10**, 487 (2015). doi: 10.1186/s11671-015-1196-5.
52. G. L. Allen, R. A. Bayles, W. W. Gile, and W. A. Jesser, Small particle melting of pure metals, *Thin Solid Films* **144**, 297 (1986).
53. R. R. Roy and B. P. Nigam, *Nuclear Physics: Theory and Experiment* (Wiley, New York, 1967).
54. K. K. Nanda, S. N. Behera, and S. N. Sahu, The lattice contraction of nanometer-sized Sn and Bi particles produced by an electrohydrodynamic technique, *Journal of Physics: Condensed Matter* **13**, 2861 (2001).